\documentclass[12pt,letterpaper]{article}
\pdfoutput=1

\usepackage{jheppub}
\usepackage{amsmath}
\usepackage{amssymb}
\usepackage{xcolor}
\usepackage{graphicx}
\usepackage{subfig}
\usepackage{bbold}
\usepackage{tabularx}
\usepackage[makeroom]{cancel}
\usepackage{multirow}
\usepackage{slashed}
\usepackage{hyperref}
\usepackage{mathtools}
\usepackage{dirtytalk}
\usepackage{tabularx}
\usepackage{rotating}
\usepackage{nicematrix}
\usepackage{caption}
\usepackage{comment}
\usepackage{array}

\newcommand{\Mpl}{M_\mathrm{Pl}}

\title{Schwinger production of wrapped branes in de Sitter and Festine Lente}

\author[a,b]{Saquib Hassan}

\emailAdd{saquib.hassan@chch.ox.ac.uk}

\affiliation[a]{Christ Church, University of Oxford, Oxford, OX1 1DP, United Kingdom}

\affiliation[b]{Rudolf Peierls Centre for Theoretical Physics, University of Oxford, Oxford, OX1 3PU, United Kingdom}

\date{\today}

\definecolor{darkgreen}{RGB}{50,150,0}

\definecolor{darkred}{RGB}{150,0,50}

\definecolor{darkblue}{RGB}{0,50,150}

\abstract{We obtain a new bound on the tension and Wess-Zumino coupling of branes in de Sitter space in a regime in which calculations in the existing literature do not apply. This result further generalizes the Festina Lente conjecture, in which one finds instanton solutions in the background of a charged black hole in de Sitter space. We obtain an instanton mediating false vacuum decay that nucleates an annular bubble, a pair of branes that wraps around the black hole. Moreover, we are able to reduce the instanton on the Nariai black hole to that of the ordinary Schwinger effect in $(1+1)d$ flat spacetime. We show that this calculation gives a novel bound in the regime where existing calculations do not hold, and we also argue that D-branes satisfy these bounds. However, in the regime in which the new instanton and the previous one are both valid, it is the previous calculation that yields a stronger bound.
}

\begin{document}

\maketitle

\section{Introduction}
\label{sec:introduction}

In recent years, there has been substantial progress towards delineating the boundary between theories in the IR which can be consistently UV completed to a theory of quantum gravity and those that cannot, yielding a plethora of research culminating in the Swampland program \cite{Vafa:2005ui,Ooguri:2006in}. There are ample recent reviews, such as  \cite{grana2021swampland,Palti:2019pca,Lehnert:2025izp,vanBeest:2021lhn,Agmon:2022thq}. 

Of special interest to us are conjectures that one can obtain using thought experiments involving black holes and instantons, such as \cite{Arkani-Hamed:2006emk,Susskind:1995da,Fichet:2019ugl,Montero:2019ekk,Montero:2021otb,Hassan:2024pht,Venken:2023hfa,Daus:2020vtf}. This point is especially true when we seek to derive bottom-up results in de Sitter backgrounds. It is here that the recent Festina Lente (FL) conjecture shines \cite{Montero:2019ekk,Montero:2021otb}. It relates particle mass and charge to the cosmological constant. In particular, a key result is that in de Sitter space with Hubble parameter $H$, a particle of mass $m$  and charge $q$ (the $U(1)$ gauge coupling is $g$) should satisfy
\begin{equation}\label{eq:FL1}
    m^2 \gtrsim qg \Mpl H,
\end{equation}
where $\Mpl$ is the Planck mass. At first sight, such a relation is perplexing as it imposes conditions on the particle spectrum $(m,g,q)$ in terms of the cosmological variable, $H$. 

Although a detailed derivation of eq. \eqref{eq:FL1} is present in \cite{Montero:2019ekk}, we nonetheless briefly outline the core argument behind it here. One considers a Reissner-Nordström black hole in a de Sitter background, specifically extremal configurations. The charged BH has two horizons, and the de Sitter background introduces a cosmological horizon. The \textit{ultracold point} is the configuration in which all three of these horizons are coincident. The black hole discharges through the Schwinger pair production \cite{Heisenberg:1936nmg, Schwinger:1951nm} of charged massive particles. In flat space, the pair production rate in a background electric field of magnitude $E$ is\footnote{For the extremal configuration solutions, $E\sim \Mpl H$. See \cite{Hassan:2024pht}.}:
\begin{equation}\label{eq:SchwingerRate}
    \Gamma/V \sim \exp{\Bigg(-\frac{\pi m^2}{qgE}\Bigg)}.
\end{equation}
If these particles are too light, then pair production will be rapid, and they will annihilate into photons. Fast decay results in the BH evolving into a super-extremal configuration \cite{Montero:2019ekk, Hiscock:1990ex, Gregory:2021ozs}. Demanding that this outcome not happen requires the pair production rate to be slow, in which case eq. \eqref{eq:FL1} holds. Then, the black hole slowly decays, eventually leading to an empty de Sitter background \cite{Montero:2019ekk}. 

In a previous paper \cite{Hassan:2024pht}, we had extended eq. \eqref{eq:FL1} to branes; we had shown that branes could be nucleated by an instanton, with a bubble carrying opposite charges on each hemisphere\footnote{See \cite{Hassan:2024nbl} for a solution in which a background electromagnetic field can decay by nucleating bubbles having hemispheres of opposite charge.}, which would screen the electric field akin to the Schwinger production of particles. Just as in the original FL, requiring this rate to not be too fast gives the constraint:
\begin{equation}\label{eq:FLbranes}
    T \gtrsim (g \Mpl H)^{6/5},
\end{equation}
where $T$ is the brane tension and $g$ is now a coupling that naturally occurs in the Wess-Zumino term in the action (we will elaborate upon this shortly). Notice the similarity with eq. \eqref{eq:FL1}. However, we had also argued that our instanton solution would become invalid when the size of the bubble is no longer much smaller that the curvature of space (in the angular directions). 

In this paper, we will attempt to overcome this limitation, and obtain new results for parts of configuration space that were out of reach in our previous work. The outline of this paper is as follows. In section \ref{sec: FLReview0} we briefly review the Festina Lente conjecture generalized to branes, based upon \cite{Hassan:2024pht}. The calculation shows how an instanton describing a spherical bubble composed of oppositely charged hemispheres can cause the background electric field to decay. And yet nevertheless, this calculation shows its own limitations when the spacetime becomes smaller and smaller. It is in this regime that a new instanton solution is necessary, and this calculation is precisely the main topic of section \ref{sec:AnnularBubble}. Interestingly, this new instanton describes an \textit{annular} - rather than spherical - bubble at the ultracold point of a Nariai black hole, and reduces to the usual worldline Schwinger effect in $(1+1)d$ flat spacetime. However, there is a notable difference: the brane's effective mass and charge are intertwined in a non-trivial manner, unlike in the regular Schwinger effect. Consequently, the annular brane has a particular charge at which the decay dominates, the \textit{Goldilocks charge}. Requiring that the instanton action satisfy a bound immediately yields a swampland conjecture. Despite this result arising from a bottom-up argument, the results are consistent with the D-branes of string theory, just as in \cite{Hassan:2024pht}. Finally, we provide a brief conclusion and discuss possible future directions in section \ref{sec:Conclusion}.

\section{Review of the \textit{Festina Lente} conjecture for branes}\label{sec: FLReview0}

It is crucial to understand that the geometry of an extremal Nariai BH at the ultracold point in the near-horizon region is $\mathrm{Mink}_2\times S^2$. We had given a fairly detailed review of this point in \cite{Hassan:2024pht}, and we encourage the reader to consult it as necessary. Explicitly, the metric at the ultracold point is 
\begin{equation}
    ds^2=-dt^2 +dz^2+R^2(d\sigma^2+\sin^2\sigma d\phi^2),
\end{equation}
and there is a field strength associated with a $U(1)$ gauge field $A$:
\begin{equation}\label{eq:RR}
    F=dA=-\frac{g^2 \mathcal{Q}}{4\pi R^2} dt\wedge dz.
\end{equation}
Here $\mathcal{Q}$ is the BH charge and $R\sim H^{-1}$. Conceptually, one should view this geometry as flat spacetime on a two-dimensional $(t,z)$ plane, with a 2-sphere of constant radius $R$ at every point on the plane. Importantly, this configuration is \textit{different} from our usual intuition of a sphere in which at each different radial coordinate, the area of the  2-sphere varies with the radial coordinate. Additionally, there is a constant electric field\footnote{Here we mean the electric field corresponding to $A$, not necessarily the electric field of electromagnetism; for instance, $A$ could be a Ramond-Ramond field. We continue to use the term \textit{electric} broadly, but context should make the meaning unambiguous.} along the $\mathbf{\hat{z}}$ direction.

In the discussion below, we will review how the nucleation of spherical branes can cause the electric field to decay. This part borrows from \cite{Hassan:2024pht}, but the calculation carries over naturally to the new instanton which we will derive in the next section.

\subsection{Brane nucleation}\label{sec:FLReview1}

\begin{figure}[h]
\centering\includegraphics[width=0.9\textwidth]{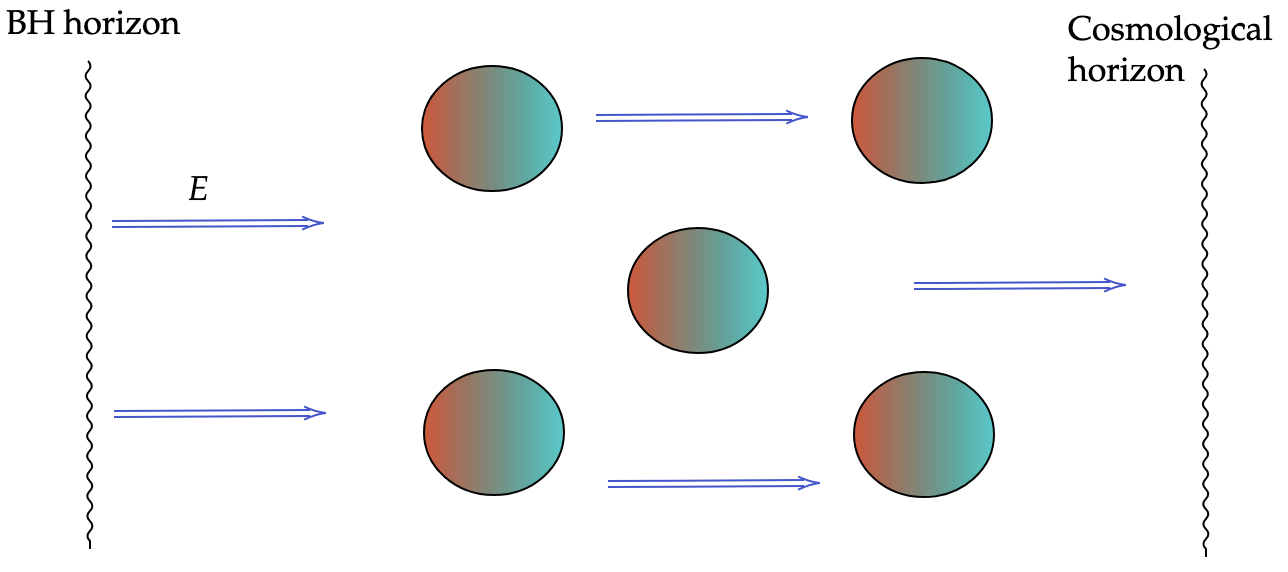}
\caption{Schematic diagram showing spherical brane nucleation. Figure from \cite{Hassan:2024pht}.}
\label{fig:fl3}
\end{figure}

We will now calculate the nucleation of a 2-brane in a flat background, where there is an electric field in the $\mathbf{\hat{z}}$ direction. The essential idea is the following: spherical branes carrying opposite charges on their northern and southern hemispheres nucleate, which screen the electric field in their interior (see Fig. \ref{fig:fl3}); the branes then expand and collide, effectively acting as substitutes for the electron-positron pair annihilation of the original Festina Lente conjecture.

Consider the following world-volume (WV) action for a brane with tension $T$ and Wess-Zumino coupling $g$:
\begin{align}\label{eq:d2action}
    I=&\int_{\mathrm{WV}} d^3\xi \sqrt{-h} \Bigg(-\frac{1}{4}F^{(\mathrm{B})}_{ab}F^{(\mathrm{B})ab}\Bigg)-T\int_{\mathrm{WV}} d^3\xi \sqrt{-h}+g\int_{\mathrm{WV}}d^3\xi\sqrt{-h}\epsilon^{abc}A_a F^{(\mathrm{B})}_{bc} \nonumber\\
    &+\int_{\mathrm{Bulk}} d^4x\Bigg(-\frac{1}{4}F_{\mu\nu}F^{\mu\nu}\Bigg).
\end{align}
Here, $F^{(\mathrm{B})}$ is the field strength corresponding to a gauge field $A^{(\mathrm{B})}$ intrinsic to the brane. The metric $h_{ab}$ is intrinsic to the brane, as are the brane coordinates $\{\xi^a\}$; the bulk coordinates are $\{x^\mu\}$. We already introduced $F_{\mu \nu}$ in eq. \ref{eq:RR}. Moreover, in Euclidean signature, the above action of eq. \ref{eq:d2action} becomes:

\begin{align}\label{eq:d2actionEuclidean}
    I_{\mathrm{E}}=&\int_{\mathrm{WV}} d^3\xi \sqrt{h} \Bigg( \frac{1}{4}F^{(\mathrm{B})}_{ab}F^{(\mathrm{B})ab}\Bigg)+T\int_{\mathrm{WV}} d^3\xi \sqrt{h}-ig\int_{\mathrm{WV}}d^3\xi\sqrt{h}\epsilon^{abc}A_a F^{(\mathrm{B})}_{bc}\nonumber\\
    &+\int_{\mathrm{Bulk}} d^4x\Bigg(\frac{1}{4}F_{\mu\nu}F^{\mu\nu}\Bigg).
\end{align}
The constant background electric field implies that $F_{t_\mathrm{E} z}=iE$; this point means that we may take $A_\mu=-iEr\cos{\sigma}\delta^{t_\mathrm{E}}_\mu$. In this background, the equation of motion for the brane gauge field is:
\begin{equation}\label{eq:eomAB0}
\partial_a\Big(\sqrt{h}F^{(\mathrm{B})ab}-2ig\sqrt{h} \epsilon^{cab}A_c\Big)=0.
\end{equation}
Viewing eq. \ref{eq:eomAB0} as a variant of the Gauss law, we see that the bulk electric field induces charges on the brane itself \cite{Myers:1999ps,Hassan:2024nbl,Hassan:2024bvb}. We assume an $O(4)$ symmetric ansatz \cite{Coleman:1977py,Callan:1977pt,Coleman:1985rnk,Coleman:1977th}:
\begin{equation}
t_{\mathrm{E}}^2+r^2=r_\star^2.
\end{equation}

Take the ansatz:
\begin{equation}\label{randt}
    r(\tau_{\mathrm{E}})=r_\star \cos{(\tau_{\mathrm{E}}/r_\star)}, \ \mathrm{and}\quad t_{\mathrm{E}}(\tau_{\mathrm{E}})=r_\star \sin{(\tau_{\mathrm{E}}/r_\star)}.
\end{equation}
Moreover, we define the projection tensors
\begin{equation}
    e^\alpha_a=\frac{\partial x^\alpha}{\partial \xi^a}.
\end{equation}
Now we take $\{\xi^a\}=\{\tau_\mathrm{E},\sigma,\phi\}$. The projection tensors become:
\begin{equation}\label{eq:projectionTensors}
    e^{t_{\mathrm{E}}}_{\tau_{\mathrm{E}}}=\cos{(\tau_{\mathrm{E}}/r_\star)},\quad e^r_{\tau_{\mathrm{E}}}=-\sin{(\tau_{\mathrm{E}}/r_\star)},\quad e^\sigma_\sigma=1,\quad e^\phi_\phi=1.
\end{equation}
Moreover, the brane metric is
\begin{equation}
    h_{ab}=g_{\alpha \beta} e^\alpha_a e^\beta_b= \begin{pmatrix}
1 & 0 & 0\\
0 & r(\tau_{\mathrm{E}})^2 & 0\\
0 & 0 & r(\tau_{\mathrm{E}})^2\sin^2{\sigma}
\end{pmatrix}.
\end{equation}
There is a solution where only $A^\mathrm{(B)}_\phi$ is non-vanishing, which follows from the $b=\phi$ component of eq. \ref{eq:eomAB0}:
\begin{align}\label{eomAphi}
    \partial_\sigma\Bigg( \frac{1}{r_\star^2 \cos^2{(\tau_{\mathrm{E}}/r_\star)} \sin\sigma} \partial_\sigma A^{(\mathrm{B})}_{\phi} -2gEr_\star \cos^2{(\tau_{\mathrm{E}}/r_\star)} \cos{\sigma} \Bigg)=-\frac{1}{\sin \sigma}\partial_{\tau_{\mathrm{E}}}^2 A^{(\mathrm{B})}_{\phi}.
\end{align}
The solution is
\begin{equation}\label{aphisol}
A^{(\mathrm{B})}_{\phi}(\tau_{\mathrm{E}},\sigma)= \frac{gEr_\star^3}{2} \cos^2{(\tau_{\mathrm{E}}/r_\star)}\sin^2{\sigma}.
\end{equation}
Viewing $g\epsilon^{abc}F^{\mathrm{(B)}}_{bc}$ as a source current $j^a$, we can convert back to $j^\alpha$ using eq. \ref{eq:projectionTensors}. The surface charge density is $j^t$:
\begin{equation}
    j^t = 2g^2 E r_\star \cos\sigma.
\end{equation}
The dependence on $\cos \sigma$ shows that the northern and southern hemispheres of the bubble are oppositely charged. Putting the solved variables back into the Euclidean action eq. \ref{eq:d2actionEuclidean} and minimizing with respect to $r_\star$, we find that 
\begin{equation}\label{rstar}
    r_\star\sim \frac{T^{1/2}}{gE},
\end{equation}
and the nucleation rate is
\begin{equation}\label{d2rate}
    \Gamma/V \sim  \exp{(-I_{\mathrm{B}})}, \quad \mathrm{with}\quad I_{\mathrm{B}}\sim \frac{T^{5/2}}{(gE)^3} .
\end{equation}
Demanding that branes not be formed too rapidly requires us to take this bounce action to be large, producing eq. \ref{eq:FLbranes}.

Finally, on the Nariai solution the radius of the 2-sphere is $\mathcal{O}(H^{-1})$, and we must require $r_\star \lesssim H^{-1}$ for the validity of the above solution since the bubble must not come close to wrapping the spacetime 2-sphere. In essence, we also require
\begin{equation}\label{eq:bubbleFits}
    T \lesssim (g \Mpl)^2,
\end{equation}
using the fact that $E\sim \Mpl H$ on the ultracold solution. We will now see how to extend the Festina Lente conjecture for branes when the condition in eq. \ref{eq:bubbleFits} no longer holds.

\section{The annular bubble}\label{sec:AnnularBubble}

\begin{figure}[h]
\centering\includegraphics[width=0.9\textwidth]{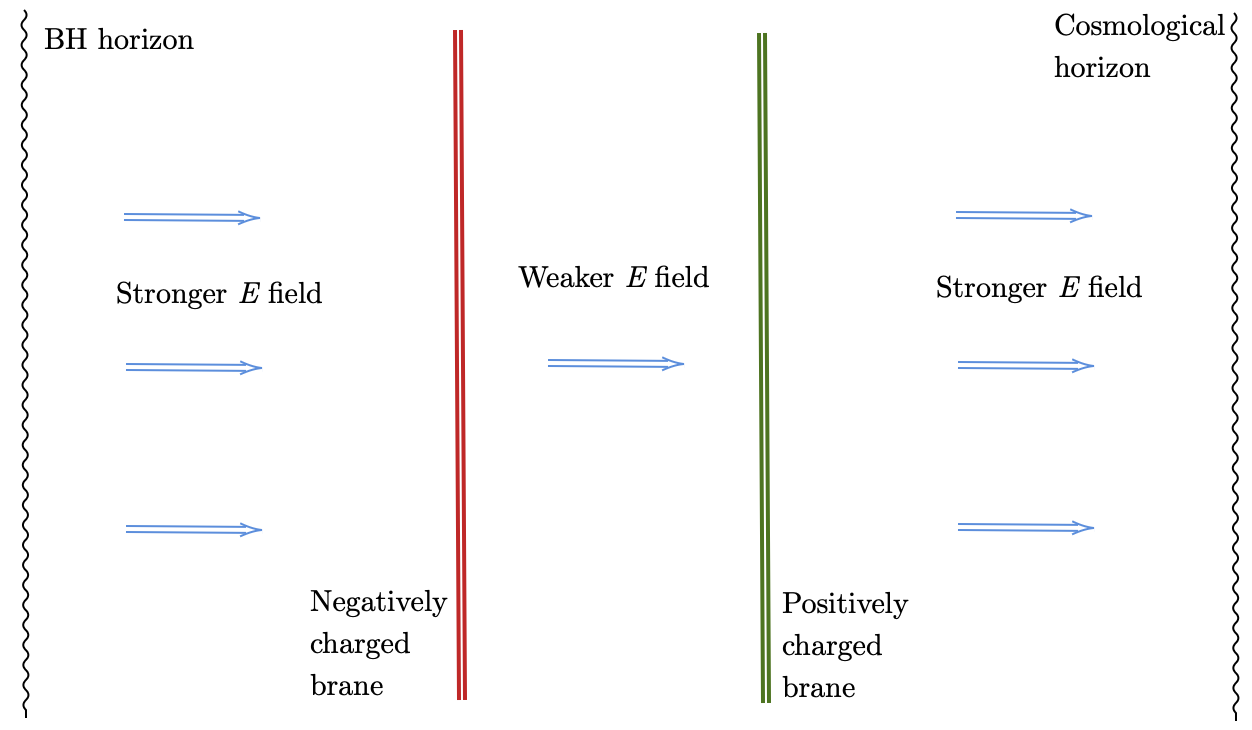}
\caption{Schematic diagram showing a pair of oppositely charged branes screening the electric field between them.}
\label{fig:Annular_brane}
\end{figure}

A limitation of the results of section \ref{sec: FLReview0} is that we assume that the nucleated bubble has a radius much smaller than the radius of the 2-sphere of the background geometry, i.e. $H^{-1}\gg r_\star$. However, we know from recent work \cite{Hassan:2026owz} that when the size of space becomes comparable to the bubble size, a different instanton can dominate and the previous solution may no longer be valid. The Euclidean action is

\begin{align}\label{eq:d2actionEuclideanAnnular}
    I_{\mathrm{E}}=&\int_{\mathrm{WV}} d^3\xi \sqrt{h} \Bigg( \frac{1}{4}F^{(\mathrm{B})}_{ab}F^{(\mathrm{B})ab}\Bigg)+T\int_{\mathrm{WV}} d^3\xi \sqrt{h}-ig\int_{\mathrm{WV}}d^3\xi\sqrt{h}\epsilon^{abc}A_a F^{(\mathrm{B})}_{bc}\nonumber\\
    &+\int_{\mathrm{Bulk}} d^4x \sqrt{G} \Bigg(\frac{1}{4}F_{\mu\nu}F^{\mu\nu}\Bigg).
\end{align}
Here the bulk metric for the geometry $R^2\times S^2$ is:
\begin{equation}
    G_{\mu \nu}= \mathrm{diag}(1,1,R^2,R^2 \sin^2 \sigma).
\end{equation}
We now seek a solution where the nucleated branes wrap around the $S^2$ directions. A pair of branes with opposite charges can then screen the electric field in their interior region (see Fig. \ref{fig:Annular_brane}).  

Let us check that such a solution exists.

\subsection{The annular instanton solution and wrapped branes}

Varying the action in eq. \ref{eq:d2actionEuclideanAnnular} with respect to $A^{(\mathrm{B})}$ the equation of motion for the brane gauge field is, as in the previous section, 
\begin{equation}\label{eq:eomAB}
\partial_a\Big(\sqrt{h}F^{(\mathrm{B})ab}-2ig\sqrt{h} \epsilon^{cab}A_c\Big)=0.
\end{equation}
Take the coordinates on the brane(s) to be $\{\xi^a\}=\{\tau_{\mathrm{E}}, \sigma, \phi\}$. The bulk coordinates are $\{x^\mu\}=\{t_{\mathrm{E}},z, \sigma, \phi\}$, remembering once again that we have already Wick rotated to Euclidean signature. Following \cite{Coleman:1977py,Callan:1977pt,Coleman:1985rnk,Coleman:1977th}, we assume there is an $O(2)$-invariant solution\footnote{Really, the symmetry group involves an extra $O(3)$ owing to rotations of the annular shells in the angular spacetime 2-sphere directions, but since these variables are spectator coordinates, it is safe to disregard this point; not to be confused with the $O(2)\times O(3)$ bounce solutions of \cite{Masoumi:2012yy}.} satisfying $z^2+t_{\mathrm{E}}^2=z_\star^2$. Here, $2z_\star$ is the distance between the branes at birth.

Before solving eq. \ref{eq:eomAB}, we need a few key ingredients. Since the line element is 
$$ ds^2=dt_{\mathrm{E}}^2+dz^2+R^2d\sigma^2+R^2 \sin^2{\sigma}d\phi^2,
$$
consider
\begin{equation}\label{eq:zandt}
    z(\tau_{\mathrm{E}})=z_\star \cos{(\tau_{\mathrm{E}}/z_\star)}, \ \mathrm{and}\quad t_{\mathrm{E}}(\tau_{\mathrm{E}})=z_\star \sin{(\tau_{\mathrm{E}}/z_\star)},
\end{equation}
which means the line element on a brane becomes $ds^2=h_{ab}d\xi^a d\xi^b$, where
\begin{equation}
    h_{ab}=
    \begin{pmatrix}
1 & 0 & 0\\
0 & R^2 & 0\\
0 & 0 & R^2\sin^2{\sigma}
\end{pmatrix}.
\end{equation}
Using eq. \ref{eq:zandt}, the non-vanishing projection tensors are the following:
\begin{equation}
e^{t_{\mathrm{E}}}_{\tau_{\mathrm{E}}}=\cos{(\tau_{\mathrm{E}}/z_\star)},\quad e^z_{\tau_{\mathrm{E}}}=-\sin{(\tau_{\mathrm{E}}/z_\star)},\quad e^\sigma_\sigma=1,\quad e^\phi_\phi=1.
\end{equation}
We can infer that $A_m=e^\mu_m A_\mu$, and thus $A_{\tau_{\mathrm{E}}}=-iEz(\tau_{\mathrm{E}})\cos(\tau_{\mathrm{E}}/z_\star).$ Putting this in eq. \ref{eq:eomAB}, we may now solve for $A^{(\mathrm{B})}$. 

We may gauge fix $A^{(\mathrm{B})}_\sigma=0$. In this gauge, $A^{(\mathrm{B})}_\tau=0$ solves the equations of motion as well. We therefore only require a non-vanishing $A^{(\mathrm{B})}_\phi$. More specifically, we find that $F^{(\mathrm{B})}_{\sigma \phi}=g^{-1}Q\sin \sigma$, where $Q$ is not fixed by the equation of motion, in contrast with the previous section\footnote{The technical reason for allowing an arbitrary $Q$ is the following. The equation of motion for the brane gauge field in terms of the bulk field strength is $d\star F^{(\mathrm{B})}=2ig F$, and in the annular embedding $F=iE dt_{\mathrm{E}}\wedge dz \propto d\tau_{\mathrm{E}}\wedge d\tau_{\mathrm{E}}=0$, which is not the case for the spherical bubble. Combining this result with the Bianchi identity $d F^{(\mathrm{B})}=0$, we see that the brane field strength is a harmonic 2-form on $S^1 \times S^2$ (which has a non-trivial second cohomology) but now the $S^2$ can support a non-vanishing magnetic flux through it, which is impossible to fix using the equations of motion.}. To see the implication of this term, it is insightful to view, from eq. \ref{eq:d2actionEuclideanAnnular}, the term $g\epsilon^{abc} F^{(\mathrm{B})}_{bc}\sim j^a$ as a current. As such $j^\tau$ is a charge density. A direct evaluation shows that the branes have charge density $ \pm Q/R^2$ localized on the brane, up to $\mathcal{O}(1)$ pre-factors. We will comment on the allowed values of $Q$ momentarily.

Having obtained $F^{(\mathrm{B})}_{\sigma \phi}$, we now return to eq. \ref{eq:d2actionEuclideanAnnular}, and carry out the integration over the angular coordinates $\{\sigma,\phi\}$, obtaining
\begin{equation}
    I_\mathrm{E}\rightarrow2\int dt_{\mathrm{E}} \Bigg( \tilde{m}\sqrt{1+\dot{z}(t_{\mathrm{E}})^2}-\tilde{q}Ez (t_{\mathrm{E}}) \Bigg).
\end{equation}
This is the worldline action for a charged particle pair in a background electric field \cite{brown2018schwinger,Ai:2020vhx}. The first term mimics the action cost of the \textit{wall} representing worldlines of the pair, and the second term represents energy difference that occurs due to the charges screening the background electric field. We have defined the effective mass and charge:
\begin{equation}\label{eq:effectiveMassAndCharge}
    \tilde{m}=4\pi R^2 T+2\pi \Big(\frac{Q}{gR}\Big)^2, \ \mathrm{and}  \ \tilde{q}=8\pi Q,
\end{equation}
respectively. In effect, we have reduced the problem of nucleating annular branes on the Nariai background at the ultracold point to that of Schwinger pair production of point charges in $(1+1)d$ flat spacetime in the worldline theory. It immediately follows from the Schwinger exponent ($\pi \tilde{m}^2/\tilde{q}E$) that the nucleation rate is
\begin{equation}\label{eq:annularRate}
    \Gamma/V\sim \exp{ (- I_{\mathrm{B}})}, \quad I_{\mathrm{B}}=\frac{\pi^2}{2QE}\Big(2R^2 T+\Big(\frac{Q}{g R}\Big)^2\Big)^2.
\end{equation}
We now turn to the question of what values $Q$ may take.

\subsection{The Goldilocks charge}

The calculation of the nucleation rate for annular bubbles above has a counterintuitive feature. 

On the one hand, as we take $Q\rightarrow 0$ in eq. \ref{eq:annularRate}, the bounce exponent acquires a large magnitude and the nucleation rate is suppressed. We expect this behavior since it is analogous to the Schwinger effect; indeed, a small charge means that the electric field is weakly screened, and thus a larger bubble is necessary so that there is a significant enough region of screened electric field to compensate for the mass of the bubble. Such a large bubble carries a higher action cost. 

On the other hand, we should then expect that as $Q$ increases, the bounce action should decrease and the nucleation rate should increase, just as in the usual Schwinger effect. A quick look at eq. \ref{eq:annularRate} shows the opposite behavior: as we raise $Q$, the bounce action increases and hence the nucleation rate drastically falls. To understand the behavior in the large $Q$ limit, it is useful to recall that on the annular bounce solution, $F^{(\mathrm{B})}_{\sigma \phi}=g^{-1}Q\sin \sigma$, which follows from the Wess-Zumino coupling, and hence $(F^{(\mathrm{B})})^2\sim Q^2$. It is precisely this term that appears in the effective mass $\tilde{m}$, which eq. \ref{eq:effectiveMassAndCharge} had hinted towards. Therefore, as $Q$ grows, the effective mass $\tilde{m}$ increases faster than the effective charge $\tilde{q}$, leading to a suppressed production rate. There is no analogous phenomenon in the regular Schwinger effect. 

Consequently, there will be a particular charge $Q_\star$ that minimizes the bounce action $I_{\mathrm{B}}$, whose value is
\begin{equation}\label{eq:GoldilocksCharge}
    Q_\star = \Bigg(\frac{2}{3}T g^2 R^4  \Bigg)^{1/2}.
\end{equation}
Approximately at this Goldilocks charge, the action is not too large due to growing effective mass, and yet not highly suppressed due to weaker screening. At $Q=Q_\star$,
\begin{equation}
    z_\star=\frac{\tilde{m}}{\tilde{q}E}\rightarrow \frac{1}{gE}\sqrt{\frac{2}{3}T},
\end{equation}
and the bounce action of eq. \ref{eq:annularRate} becomes:
\begin{equation}\label{eq:AnnularBounce}
    I_{\mathrm{B}} \sim \frac{R^2 T^{3/2}}{gE}.
\end{equation}

In closing, let us also revisit the question of what possible values $Q$ could be. Previously, we took $Q$ as a continuous parameter. However, this parameter is defined by the following relation:
\begin{equation}
    \int_{S^2} F^{\mathrm{(B)}}=\frac{4\pi Q}{g}.
\end{equation}
Once again, $F^{\mathrm{(B)}}$ is the field strength corresponding to a brane's intrinsic $U(1)$ gauge group, and not the gauge group under which the BH is charged. Dirac quantization requires
\begin{equation}
    \int_{S^2} F^{\mathrm{(B)}}=\frac{2\pi n}{g'},
\end{equation}
where $g'$ is the global charge corresponding to this $U(1)$, and $n$ is an integer. As such, $Q=gn/2g'$ can only take discrete values labeled by $n$. When these spacings are close, a continuous approximation is good, but otherwise one should choose the nearest discrete value of $Q$ around $Q_\star$ such that the bounce action is minimized. Such a change may affect the bounce action by slightly modifying the prefactor, but in the constraints we find below, we are unable to fix these $\mathcal{O}(1)$ factors in any case. A difficulty can arise if the charge lattice spacing is so coarse that even the smallest step $\delta Q$ is much larger than $Q_\star$. In that case, a change in the action would vary as $I_\mathrm{B}(\delta Q)/I_\mathrm{B}(Q_\star)\sim (\delta Q/Q_\star)^3 \gg 1$. Then the difference could be substantial.

On a tangential note, in the case of a D2 brane, the DBI action fixes $Q$ in terms of the brane tension. Indeed, $F^{\mathrm{(B)}}=2\pi \alpha' T^{1/2} f_{(2)}$ where
\begin{equation}
    \int_{S^2} f_{(2)}= 2\pi n.
\end{equation}
Then, we see that the allowed values of the parameter are $Q=\pi \alpha' g T^{1/2}n$.

\subsection{Constraints on branes}

As in the original FL conjecture, we should insist that the bounce action be larger than unity, up to numerical $\mathcal{O}(1)$ factors. Requiring $I_\mathrm{B}\gtrsim 1$, we obtain from eq. \ref{eq:AnnularBounce} the following constraint:
\begin{equation}\label{eq:annularConstraint}
    T \gtrsim (g \Mpl)^{2/3} H^2,
\end{equation}
where we have used the fact that $R\sim H^{-1}$ on the Nariai solution.

The constraint of eq. \ref{eq:FLbranes} applies when the spherical bubble (of section \ref{sec: FLReview0}) fits inside the spacetime geometry, in particular that the angular directions on the Nariai $S^2$ not be smaller than the critical bubble itself which would make the solution totally pathological. This condition ($r_\star \sim T^{1/2}/gE \lesssim H^{-1} $) required $T \lesssim (g \Mpl)^2$. In that case, the spherical bubble produced the condition $T\gtrsim (g\Mpl H)^{6/5}$ of eq. \ref{eq:FLbranes}. It is worth asking if the new annular solution leads to any additional conditions in the regime ($r_\star \lesssim H^{-1}$) where \textit{both} the previous spherical solution and the new annular solution are valid. The ratio of the bounce actions for both bubbles is

\begin{equation}\label{eq:ratio}
    \frac{I_{\mathrm{B}}^{\mathrm{Annular}}}{I_{\mathrm{B}}^{\mathrm{Spherical}}}\sim \frac{T^{3/2}(gEH^2)^{-1}}{T^{5/2}(gE)^{-3}} \sim \Big(\frac{1}{r_\star H}\Big)^2 \gtrsim 1,
\end{equation}
which is to say that the annular bubble production rate is exponentially suppressed relative to the spherical bubble nucleation rate whenever the spherical bubble fits in the spacetime, and therefore we do \textit{not} acquire a stronger inequality using the annular solution. In essence, we have one particular saddle point solution (corresponding to the spherical bubble) dominating the other saddle point solution (the annular bubble).

The matter is markedly different when $r_\star \gtrsim H^{-1}$. Then we no longer trust the spherical instanton as being a valid saddle point solution, and this time the bound in eq. \ref{eq:annularConstraint} is all we have.

\subsection{String consistency}

In the spirit of \cite{Hassan:2024pht}, we would also like to see if eq. \ref{eq:annularConstraint} is consistent with the D-branes we would obtain from string theory. The essential idea is to view the 2-brane as a wrapped (2+$n$) brane with an internal $n$-cycle (the internal volume is $V_n$). Define the dimensionless internal volume as $\mathcal{V}_n=M_s^n V_n$, where $M_s$ is the string scale (see \cite{Hassan:2024pht} for a brief review, as well as \cite{Polchinski:1998rq,Polchinski:1998rr} for detailed coverage).

Recall that the brane tension is $T_0=M_s^3/g_s$ where $g_s$ is the string coupling, and the subscript $0$ signifies the unwrapped D2 brane. Then $g_0 \Mpl \sim T_0^{1/2}$. If the coupling arises from $C_1$ in Type IIA by completing the integral over the $n$ internal cycles in 
\begin{equation}
    I \supset M_s \int_{3+n} C_1 \wedge F^{(\mathrm{B})} \wedge (F^{(\mathrm{B})})^{n/2},
\end{equation}
then a further rescaling shows that $T=T_0 \mathcal{V}_n$ and $g=g_0 \mathcal{V}_n^{-1/2}$. Then using eq. \ref{rstar} we see that 

\begin{equation}
    r_\star H\sim \frac{T^{1/2}}{g \Mpl}\sim \mathcal{V}_n.
\end{equation}
Therefore, $r_\star\gg H^{-1}$ for large internal cycles, which is the regime in which we are most interested when the annular bubble solution is the most relevant, as we saw from eq. \ref{eq:ratio}.\footnote{In the opposite regime, it is the spherical bubble nucleation process that dominates, and we have already checked that for that case, branes in string theory satisfy the relevant condition in \cite{Hassan:2024pht}.} Putting these pieces together using eq. \ref{eq:AnnularBounce}
\begin{equation}
    I_{\mathrm{B}}^{\mathrm{Annular}} \sim \frac{R^2 T^{3/2}}{gE}\sim \frac{\mathcal{V}_n^2}{g_s}\Bigg(\frac{M_s}{H}\Bigg)^3 \gg 1,
\end{equation}
where the last inequality follows from $M_s \gg H$, and the fact that we consider weak coupling. Actually, as the wrapped volume increases, the bound becomes easier to satisfy. Furthermore, if the coupling is inherited from $C_{n+1}$, there too we find that $I_{\mathrm{B}}^{\mathrm{Annular}}\gg 1$. This result is a non-trivial check on consistency with string theory.

\section{Conclusion and outlook}\label{sec:Conclusion}

We have extended the earlier de Sitter constraints on brane tension and coupling arising from the spherical instanton \cite{Hassan:2024pht} to the case where the spherical instanton solution is no longer valid owing to the size of the instanton being too large. We instead found an annular instanton solution, which we reduced to a Schwinger pair production calculation in $(1+1)d$. This bounce action then produced a new bound on the tension and coupling of branes. In essence, we have further extended the Festina Lente conjecture for branes. This development is especially interesting since there are so few avenues for swampland conjectures when the universe is of a de Sitter background, and hence bottom-up calculations of the kind here are particularly necessary.

There are notable possible directions moving forward. For instance, the annular instanton of section \ref{sec:AnnularBubble} will give a change in the spacetime geometry upon nucleation, and it may therefore be possible to check how the spacetime changes without the need for rapid decay of the electric field. In particular, metric junction conditions could allow for a more rigorous calculation along the lines of \cite{Aalsma:2023mkz}, although we leave this matter to future work. Moreover, it would be interesting to explore additional implications for the D-branes of string theory. Also, another possible work would be to explore the discharge process in higher dimensions, and see whether or not additional subtleties emerge. Indeed, we had shown in \cite{Hassan:2024pht} that in higher dimensions, one obtains upper bounds on the brane tension rather than lower bounds as in eq. \ref{eq:FL1} or eq. \ref{eq:FLbranes}.

\section*{Acknowledgements}
SH is a Junior Research Fellow of Christ Church, University of Oxford, and is grateful for their support. SH thanks John March-Russell and Georges Obied for useful discussions.  For the purpose of Open Access, the author has applied a CC BY public copyright license to any Author Accepted Manuscript version arising from this submission.

\bibliographystyle{JHEP}
\bibliography{refs.bib}

\end{document}